\documentclass[aps,prb,twocolumn,superscriptaddress,amsmath,amssymb,floatfix,nofootinbib]{revtex4-2}

\usepackage{graphicx}
\usepackage{bm}
\usepackage{xcolor}
\usepackage[colorlinks=true,allcolors=blue]{hyperref}
\usepackage{siunitx}
\usepackage{nicefrac}

\newif\ifdraftmode
\draftmodefalse

\ifdraftmode
  \newcommand{\todo}[1]{\textcolor{red}{\textbf{[TODO:} #1\textbf{]}}}
  
  \newcommand{\query}[1]{\textcolor{violet}{\textsf{\small [?~#1]}}}
\else
  \newcommand{\todo}[1]{}
  
  \newcommand{\query}[1]{}
\fi

\newcommand{\GL}{\Gamma_{\mathrm{L}}}
\newcommand{\dEx}{\Delta_{\mathrm{X}}}

\newcommand{\Ttwo}{T_{2}}

\newcommand{\Tone}{T_{1}}
\newcommand{\Ex}{E_{x}}
\newcommand{\ax}{a_{x}}

\newcommand{\Plas}{P_{\mathrm{laser}}}
\newcommand{\nfc}{n_{\mathrm{FC}}}
\newcommand{\nx}{n_{\mathrm{X}}}

\begin{document}

\title{Collision-Limited Exciton Coherence in Germanium}

\author{M.~Wajs}
\affiliation{Department of Engineering Physics, Polytechnique Montréal,
  C.P.~6079, Succ.~Centre-ville, Montréal, Québec H3C 3A7, Canada}
\author{S.J.~Michel}\affiliation{Department of Engineering Physics, Polytechnique Montréal,
  C.P.~6079, Succ.~Centre-ville, Montréal, Québec H3C 3A7, Canada}

 \author{R.R. Sumathi}
\affiliation{Leibniz-Institut für Kristallzüchtung, Max-Born-Str. 2, 12489 Berlin, Germany} 
 \author{P.C. Palleti} 
\affiliation{Leibniz-Institut für Kristallzüchtung, Max-Born-Str. 2, 12489 Berlin, Germany}
\author{O.~Moutanabbir}
\affiliation{Department of Engineering Physics, Polytechnique Montréal,
  C.P.~6079, Succ.~Centre-ville, Montréal, Québec H3C 3A7, Canada}
\affiliation{Institut Lassonde, Polytechnique Montréal}
\author{S.~Francoeur}
\email{sebastien.francoeur@polymtl.ca}
\affiliation{Department of Engineering Physics, Polytechnique Montréal,
  C.P.~6079, Succ.~Centre-ville, Montréal, Québec H3C 3A7, Canada}

\date{\today}


\begin{abstract}
The coherence time $\Ttwo$ of excitonic transitions, free or bound to impurities, is a key figure of merit for germanium-based optical quantum technologies. Bound excitons, for instance, are candidates for single-photon sources and spin-photon interfaces. We identify what limits this coherence for free excitons in high-purity Ge. We extract the Lorentzian width $\GL$ of the phonon-assisted free-exciton photoluminescence lines, using a lineshape model that accounts for thermal, instrumental, density-of-states and fine-structure contributions, and obtain $\Ttwo$ from $2\hbar/\GL$. Because  $\GL$ is directly proportional to the density of the colliding particles, its dependence on excitation power $\Plas$  discriminates between collisions with excitons and free carriers. At low temperature, $\GL \propto \Plas^{0.53\pm0.01}$ over nearly three decades, tracking the free carrier density rather than the exciton density. The photoluminescence intensity scales as $I_{\mathrm{PL}} \propto \GL^{\beta}$, with $\beta=1.9\pm 0.1$, even in strongly nonlinear excitation regimes, while exciton-exciton collisions would give $\beta=1$. Between 5 and 30~K, $\GL$ increases with an effective activation energy of $(3.4\pm0.3)$~meV, consistent with thermal dissociation of excitons into free carriers. Over the explored excitation range, $\Ttwo$ decreases from 3.8~ps to about 0.1~ps. Because above-gap excitation inevitably creates long-lived free carriers, similar limitations should apply to other indirect-gap semiconductors, and resonant or quasi-resonant excitation will be required to preserve coherence.
\end{abstract}

\maketitle

\section{Introduction}

Germanium is re-emerging as a host material for quantum technologies. Its high carrier mobility, strong spin-orbit coupling, compatibility with silicon processing, and nuclear spin-free isotopes have made Ge and its heterostructures a leading platform for hole spin qubits~\cite{Scappucci2021}.  Recent advances in materials engineering have also mitigated the two drawbacks that held germanium back. First, the unstable and defect-prone native oxide of Ge can be avoided by growing Ge-on-Si heterostructures or by replacing it with a foreign oxide~\cite{Kamata2008, Choudhary2023}. Second, the band structure of Ge can be altered by strain, doping or alloying, turning it into an efficient direct-gap emitter ~\cite{SanchezPerez2011, Moutanabbir2021, Fischer2022}.

This last aspect opens a promising optical route to quantum technologies based on an efficient group IV light emitter. Single optically active point defects have been isolated in silicon, emitting single photons at telecommunication wavelengths~\cite{Redjem2020}. Some of these centers have spin-selective bound-exciton transitions and act as spin-photon interfaces~\cite{Bergeron2020}. Germanium shares many of the material advantages of silicon, adds a much stronger spin-orbit coupling and a band structure that can be engineered toward efficient emission, and is therefore a natural candidate for the design of spin-photon interfaces. 

Any scheme that maps a spin or charge state onto an emitted photon requires the excitonic transition to remain phase-coherent for the duration of the optical operation, a time bounded by its homogeneous coherence time $\Ttwo$ or, equivalently, by its homogeneous linewidth. Establishing what sets this linewidth, and on which experimentally controllable parameters it depends, is therefore a prerequisite for assessing the level of coherence germanium can support. Free excitons in high-purity bulk germanium are the natural reference system for this question, since the collisional processes that dephase them, in particular scattering by photoexcited free carriers, are also present around any optically addressed center under above-gap excitation.

A homogeneously broadened emission line of width $\GL$ is associated with a coherence time 
\begin{equation}
  \Ttwo = \frac{2\hbar}{\GL}. 
  \label{eq:T2}
\end{equation}
Therefore, a luminescence lineshape analysis accurate enough to separate $\GL$ from density-of-states, thermal, instrumental and fine-structure contributions provides a spectroscopic measurement of $\Ttwo$. In germanium at low temperature, $\GL$ is dominated by collisions within the photoexcited gas of excitons and free carriers. The nature of the colliding particules limiting the exciton coherence remains to be determined, along with the influence of temperature and particule density.

Thomas \textit{et al.}~\cite{Thomas1976} attributed the Lorentzian broadening of Ge photoluminescence to exciton-exciton collisions. Their measurements were performed between \num{3.0} to \qty{5.0}{\kelvin} in the presence of electron-hole droplets, where the free-carrier density was estimated to be $10^{-3}$ to $10^{-2}$ of the exciton density. They concluded that exciton-exciton collisions  dominated despite the much higher efficiency of exciton-carrier collisions. Their attribution was however not tested: the excitation power was kept fixed, so that the two mechanisms, which scale differently with excitation density, could not be unambiguously distinguished, and the temperature dependence of their linewidth is equally compatible with a thermal dissociation of excitons into free carriers (Sec.~\ref{sec:temperature}). As the temperature increases, excitons dissociate into free electrons and holes, which interact with excitons through a longer-range, partly Coulombic potential, and exciton-carrier collisions are expected to dominate. Although needed to complete the picture of excitonic decoherence in germanium, this regime has not yet been characterized.

Measurements in other semiconductors show how efficient free carriers are as colliding particles. Time-resolved measurements in GaAs found exciton--carrier collisions to be about ten times more efficient than exciton--exciton collisions for bulk excitons~\cite{Schultheis1986}, and eight times for quantum-well excitons~\cite{Honold1989}. Germanium, with its indirect gap, has very different recombination dynamics from GaAs. Nevertheless, this result suggests that even a modest fraction of thermally dissociated excitons could dominate the dephasing, and that the crossover from exciton-limited to carrier-limited coherence in germanium may occur at temperatures only slightly above the range studied in Ref. \cite{Thomas1976}.

In this work, we use a comprehensive model of indirect PL lineshapes to accurately extract $\GL$, and hence $\Ttwo$. In the temperature and density range explored, we show that collisions with free carriers, rather than with other excitons, limit the exciton coherence in germanium. Our results thereby extend the low-temperature picture of Thomas \textit{et al.}\ to the regime where thermally dissociated carriers dominate. Two independent measurements support this conclusion: the excitation-power dependence of $\GL$ and its temperature dependence. 

The paper is organized as follows. Section~\ref{sec:theory} relates the Lorentzian width to the coherence time within the impact theory and derives the distinct density dependences expected for exciton--exciton and exciton--carrier collisions. Section~\ref{sec:methods} describes the experimental methods and Section~\ref{sec:lineshape} presents the indirect PL lineshape model used to extract $\GL$. Sections~\ref{sec:power} and \ref{sec:temperature} present the power and temperature dependence. Finally, Section~\ref{sec:coherence} converts these results into exciton coherence times and discusses their implications for future development of the Ge semiconductor platform for quantum applications.

\section{Collisional decoherence}
\label{sec:theory}

Homogeneous, excitation density-independent contributions, such as dephasing by acoustic phonons or recombination at defects, add a constant to the Lorentzian width $\GL$ at fixed temperature and will appear as a linewidth floor in the limit of vanishing excitation. Inhomogeneous contributions, including residual strain and isotopic disorder along with the limited instrumental resolution, are not Lorentzian. They contribute to an additional broadening taking the form of a Gaussian of width $\sigma$ convolved with the emission. Processes that remove excitons from the collection volume, such as the important and fast lateral diffusion in Ge, affect the intensity of the emission, but not its energy. The remaining homogeneous linewidth $\GL$ is the rate at which the coherence of the emitting exciton is terminated. Many processes broaden this linewidth and their scaling with excitation can be used to identify the population responsible. 

This section describes how the excitation power and temperature is connected to $\GL$. Subsection~\ref{sec:coherence1} relates the Lorentzian width to the coherence time. Subsection~\ref{sec:weisskopf} evaluates the width within Weisskopf impact theory and establishes that it is proportional to the density of colliding particles. Subsection~\ref{sec:candidates} applies this result to the two candidate particles: excitons and free carriers. Since their densities scale differently with excitation and temperature, the two mechanisms are distinguishable.

\subsection{Lorentzian broadening as a measure of coherence}
\label{sec:coherence1}

The exciton coherence is lost through any process that randomizes the phase of its wavefunction, whether or not it destroys the exciton. The coherence time thus combines population decay and pure dephasing, and sets the Lorentzian width through Eq.~(\ref{eq:T2}). Once $\GL$ is separated from the other contributions to the lineshape (Sec.~\ref{sec:lineshape}), the Lorentzian width of a photoluminescence line is a direct  spectroscopic measurement of the coherence time $\Ttwo$.

\subsection{Impact theory}
\label{sec:weisskopf}

Collision-induced dephasing is modelled within the impact theory
originally developed for atomic gases~\cite{Weisskopf1932, Foley1946} and applied to plasmas~\cite{Griem1974} and charge
carriers in semiconductors~\cite{Thomas1976,Schultheis1986}. 

A colliding particle passing the exciton along a straight-line trajectory with impact parameter $b$ and relative velocity $v$ shifts the phase of the oscillating dipole by
\begin{equation}
  \Delta\phi(b,v) = \frac{1}{\hbar}\int_{-\infty}^{\infty}
  V\!\left(\sqrt{b^{2}+v^{2}t^{2}}\,\right)dt ,
  \label{eq:phasejump}
\end{equation}

\noindent where $V$ is the interaction energy between the exciton and the colliding particle. In this model, phase jumps induced by successive collisions are mutually independent. Averaging the dipole correlation function over a Poisson sequence of such phase jumps gives an exponential decay of the coherence at a rate given by ~\cite{Foley1946, Sobelman1995}
\begin{equation}
  \frac{\GL}{2}  = 2\pi\hbar \, n\bar{v}\int_{0}^{\infty}
  \left(1 - \cos \Delta\phi\right) b\, db ,
  \label{eq:impact}
\end{equation}
where $n$ is the density of colliding particles and $\bar{v}$ is their average relative velocity. For a power-law potential $V(r)=C_{m}r^{-m}$, the phase grows steeply as the impact parameter $b$ decreases, $\Delta\phi = \alpha_m C_{m}/(\hbar \bar{v} b^{m-1})$,  where $\alpha_m = \sqrt{\pi} \Gamma\left(\frac{m-1}{2} \right)/\Gamma\left(\frac{m}{2}\right) $. The weight $(1-\cos\Delta\phi)$ has two simple limits. At small $b$, the phase sweeps through many multiples of $2\pi$, so $\cos\Delta\phi$ averages to zero and the weight saturates at unity: each close encounter contributes its full geometric cross-section. At large $b$, the weight falls as $\Delta\phi^{2}/2$, and the integrand converges provided that $m>2$. The integral can hence be characterised by the geometric  length, $\rho_c$, defined by $\Delta\phi(\rho_c)=\pi$. Collisions with $b\lesssim\rho_c$ randomise the phase, while those with $b\gtrsim\rho_c$ contribute perturbatively. Writing the result in terms of this geometric cross-section gives 
\begin{equation}
  \GL = Q_m\,\pi\rho_c^{2}\,\bar{v}\,n\,\hbar ,
  \label{eq:weisskopf}
\end{equation}

\noindent where all numerical constants are gathered in $Q_m$. An abrupt step at $\rho_c$ would give $Q_m=2$, but the exact values (Table~\ref{tab:Qm}) are substantially larger,
reflecting the sizeable contribution of weak, distant collisions, which are most important for low $m$. For $m=6$, this result reproduces the classic van der Waals coefficients~\cite{Foley1946}.

\begin{table}[b]
  \caption{Coefficient $Q_{m}= 2\pi^{2/(m-1)} \Gamma\left(\frac{m-3}{m-1} \right) \cos \left(\frac{\pi}{m-1}\right)$ for a  power-law interaction $V(r) = C_{m}r^{-m}$.}
  \label{tab:Qm}
  \begin{ruledtabular}
  \begin{tabular}{lcccc}
    $m$   & 4    & 5    & 6    & 7    \\
    \hline
    $Q_m$ & 5.75 & 4.44 & 3.81 & 3.44 \\
  \end{tabular}
  \end{ruledtabular}
\end{table}

Equation~(\ref{eq:weisskopf}) establishes that the linewidth $\GL$ is proportional to the density of the colliding particles and that the decoherence rate therefore inherits the excitation-power and temperature dependence of that population. Finally, $\rho_{c}$ itself depends on velocity and 

\begin{equation}
  \GL \propto C_{m}^{\frac{2}{m-1}}\,\bar{v}^{\,\frac{m-3}{m-1}}\, n .
  \label{eq:vscaling}
\end{equation}

\noindent For interactions between a charge and a dipole,  ($m=4$), $\GL \propto C_4^{2/3}\,\bar{v}^{1/3}\,n$, and, with $\bar{v}\propto (k_BT/\mu)^{1/2}$, the explicit temperature dependence is relatively weak, $T^{1/6}$ and the temperature dependence of $\GL$ will be set by the temperature dependence of particle density $n$.

\subsection{Discriminating excitons and free carriers}
\label{sec:candidates}

The two candidate mechanisms differ in the density $n$ that enters Eq.~(\ref{eq:weisskopf}) and in the range of their interactions. In an exciton--exciton collision, both particles are electrically neutral and the leading interaction is the fluctuating-dipole (van der Waals) term:  $m=6$ and $\GL$ is linear in the exciton density, $n = \nx$. 

In exciton--free-carrier collisions, the exciton is likewise neutral, so the monopole term vanishes and the incoming carrier does not experience a bare Coulomb potential. Outside the exciton, it sees the field of the dipole it induces,
\begin{equation}
  V(r) = -\frac{1}{2}\,
  \frac{\alpha_{v}\,e^{2}}{4\pi\epsilon_{0}\epsilon_{r}\,r^{4}},
  \qquad m = 4 ,
  \label{eq:induceddipole}
\end{equation}

\noindent where $\alpha_{v}$ is the polarizability volume of the exciton. This is the standard charge--neutral polarization interaction. Its range lies between the neutral--neutral van der Waals and the bare Coulomb potential. Treating the
exciton as a hydrogenic system with Bohr radius $\ax$ gives $\alpha_{v} = \tfrac{9}{2}\ax^{3}$. The anisotropy of the L-valley electron mass makes this an estimate, but the quantities derived here depends only weakly on $\alpha_{v}$. Here, $\GL$ is linear in the free carrier density $n = \nfc$. With $e^{2}/(4\pi\epsilon_{0}\epsilon_{r}\ax) = 2\Ex$, Eq.~(\ref{eq:induceddipole}) gives $C_{4} = \tfrac{9}{2}\Ex\ax^{4}$, and the collision radius is
\begin{equation}
  \rho_{c} = \left(\frac{9\,\Ex\ax^{4}}{4\,\hbar\bar{v}}\right)^{1/3}.
  \label{eq:rhoc}
\end{equation}

\noindent Equation~(\ref{eq:induceddipole}) presupposes that the free carrier does not resolve the electron and hole separately and that collisions contributing to $\GL$ have impact parameters exceeding the Bohr radius. 

In both cases, the exponent assures convergence and Eq.~(\ref{eq:weisskopf}) is valid. The exciton--carrier interaction is the longer-ranged and stronger of the two. It was indeed observed that exciton--carrier collisions broaden emission far more efficiently than exciton--exciton collisions~\cite{Honold1989}.

\section{Experimental methods}
\label{sec:methods}

All measurements were performed on high-purity single-crystal natural germanium. The crystals were grown in the [100] direction by the Czochralski method under a pure hydrogen atmosphere. Before growth, the starting material was purified to 13N by multiple-zone refining. Details of the crystal growth and processing are given in Ref.~\cite{Palleti2024}. The samples were $6\times6$~mm$^{2}$, 0.5~mm thick. Hall effect measurements at \qty{77}{K} showed p-type conductivity, with a net carrier concentration of \qtyrange[range-units=single,range-exponents=combine]{5e11}{9e11}{\per\centi\metre\cubed}. The corresponding resistivity was between \num{e2} and \qty{e3}{\ohm\centi\metre}. Samples were mounted in a closed-cycle cryostat under high vacuum, reaching base temperatures of about \SI{5}{K}. Excitation was provided by a 1059~nm continuous-wave Nd:YAG laser. Emission was dispersed by a 550~mm Czerny--Turner spectrometer equipped with a 600~mm$^{-1}$ grating and detected with a superconducting nanowire single-photon detector (SNSPD) operating at sub-kelvin temperature and optimized for detection near 1.8~$\mu$m. The resolution of the detection system is \qty{0.2}{\milli\electronvolt}. A 1300~nm long-pass filter removed the laser reflection and scatter. Spectral calibration was performed against Ne emission lines, giving a wavelength uncertainty lower than 0.2~nm. Excitation power was varied using a combination of neutral density filters and laser diode current. 

Throughout this study, the total incident laser power is quoted rather than density. This choice results from the importance of carrier diffusion in Ge: even if carriers are locally photocreated, they quickly out-diffuse into a much larger volume. The electron diffusion length in high-quality Ge can reach several millimeters at room temperature~\cite{Jacoboni1981, Smirl1982}, far exceeding any practical excitation beam waist. The equilibrium carrier distribution is therefore set by lateral out-diffusion. We verified this explicitly by alternating between a 250~mm lens (NA~$=0.006$) and an NA~$=0.42$ objective for excitation: despite a difference of more than three orders of magnitude in excitation area, the PL intensities and linewidths varied by less than 50\%. All spectra presented here were acquired with the long focal length lens, for which the excitation spot diameter is $\sim 100~\mu$m. 
\section{\mbox{$\text{Ge}$} emission lineshape}

\label{sec:lineshape}

\begin{figure}[t]
  \centering
   \includegraphics[width=\linewidth]{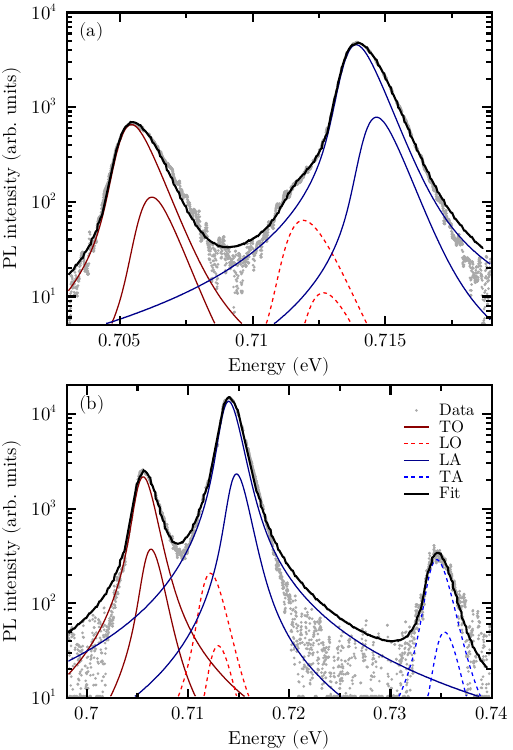}
  \caption{PL spectra of Ge at (a)~low and (b)~high excitation power. Panel (a) shows the TO, LO and LA replicas and Panel (b) also includes the TA replica. The LO-assisted replica, seldom reported because of its forbidden character and low intensity, is clearly resolved in (a) thanks to the small collisional broadening. Grey points: experiment. Black: full model of Sec.~\ref{sec:lineshape}. Colored lines: individual replicas. The agreement extends over three orders of magnitude in intensity; the residual deviations in the high-energy tails arise mainly from effects not included in the model, such as band non-parabolicity.}
  \label{fig:spectra}
\end{figure}

Figure~\ref{fig:spectra} shows spectra measured at low (a) and high (b) excitation power (black lines). They exhibit emission lines due to recombination of free excitons assisted by TO, LO, LA and TA phonons. Figure~\ref{fig:spectra}(a), measured at low excitation and lowest decoherence rate, clearly displays the LO-assisted replica, which is elusive in the literature because of its forbidden character, its weak intensity, and its proximity to the strong LA replica. We locate it \qty{2.4\pm 0.3}{\milli\electronvolt} below the LA peak, consistent with an earlier report~\cite{Lieten2012}. 

To analyse these experimental spectra, we use a lineshape model for indirect photoluminescence in Ge with four elements: the spectral lineshape of phonon-assisted transitions, the fine structure of the exciton ground state, Lorentzian broadening, and Gaussian broadening. Each is examined in turn in the next subsections. 

\subsection{Theoretical lineshape}

The analysis rests on the lineshapes derived by Elliott~\cite{Elliott1957} for phonon-assisted exciton transitions. In Ge, the strong spin--orbit coupling requires the selection rules to be evaluated within the double group: the matrix elements are independent of exciton momentum to leading order for LA- and TO-assisted transitions (allowed) and linear in momentum for TA- and LO-assisted transitions (forbidden)~\cite{Thomas1976}. The resulting lineshapes are

\begin{equation}
  I_0(E) \propto
  \begin{cases}
    E^{1/2}e^{-\nicefrac{E}{k_{B}T}} & \text{for LA, TO},\\[2pt]
    E^{3/2}e^{-\nicefrac{E}{k_{B}T}} & \text{for TA, LO},
  \end{cases}
  \label{eq:elliott}
\end{equation}

\noindent where $E\geq 0 $ is the exciton kinetic energy related to the photon energy by $\hbar\omega = E_g - E_b - \hbar\Omega + E$ involving the indirect gap $E_g$, the exciton binding energy $E_b$ and the phonon energy $\hbar\Omega$.

\subsection{Excitonic ground-state splitting}

In germanium, the conduction-band minima lie at the $L$ points. Constant-energy surfaces take the shape of ellipsoids elongated along $\langle 111\rangle$ and the electron effective mass is strongly anisotropic. An $L$-exciton therefore has only axial symmetry about the valley axis. In this lower symmetry, the fourfold degeneracy of the $\Gamma_8^+$ ($J = 3/2$) hole is partially lifted: hole states with angular-momentum projections $|m_J| = 1/2$ and $3/2$ on the valley axis bind with different energies, splitting the excitonic ground state by $\dEx$. The group-theoretical analysis of Ref.~\cite{Lipari1971} shows that the resulting fine structure consists of two Kramers doublets, $L_6^+$ and $L_4^+ \oplus L_5^+$, with identical optical transition strengths. The latter is formed by two one-dimensional representations that are degenerate under time-reversal symmetry.

The splitting $\dEx$ has been calculated~\cite{Kane1975, Altarelli1976}, measured in absorption~\cite{Gross1971, Frova1975}, and used to model PL lineshapes~\cite{Guillaume1973, Lo1974}. Here we extract $\dEx$ in two independent ways from an extended set of PL spectra: directly from the lineshape, and from the temperature dependence of the relative intensity of the two doublets.

\begin{figure}[t]
  \centering
  \includegraphics[width=\linewidth]{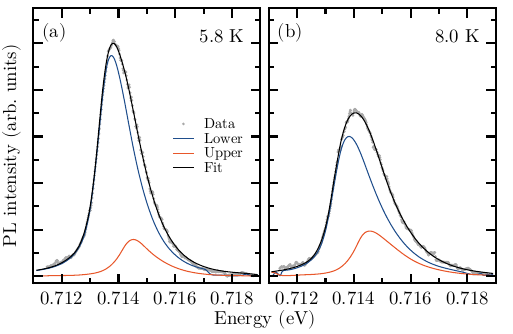}
  \caption{LA-assisted emission at electronic temperatures of (a)~5.8~K and (b)~8.0~K. Points: data. Black: total fit. Blue and orange: lower and upper components of the excitonic ground state, separated by $\dEx$. The relative weight of the upper component increases with temperature, reflecting thermal population.}
  \label{fig:splitting}
\end{figure}

The splitting is best resolved at intermediate temperatures. Below $\sim\qty{4}{\kelvin}$, the upper component carries less than 10\% of the emission, and above $\sim\qty{10}{\kelvin}$, thermal broadening of the lineshape ($k_\mathrm{B}T \gtrsim \dEx$) masks the splitting. Between these limits, the splitting visibly affects the lineshape. Figure~\ref{fig:splitting} shows LA-assisted PL at electronic temperatures of 5.8~K and 8.0~K, fitted with both the splitting and the relative amplitude of the two doublets left free.
A simultaneous fit of 18 spectra with $\dEx$ common to all spectra yields $\dEx = \qty{0.77 \pm 0.05}{\milli\electronvolt}$.

The relative intensities of the two doublets provide a second estimate, based on their populations rather than their energy separation. Assuming equal transition strengths~\cite{Lipari1971}, the intensity ratio of the upper to the lower component, $r = \exp(-\dEx/k_\mathrm{B}T)$, gives $\dEx = \qty{0.7 \pm 0.2}{\milli\electronvolt}$, consistent with the lineshape value: the two doublets are thermally populated at the electronic temperature.

As shown in Table~\ref{tab:splitting}, our values agree with that of Gross \textit{et al.}~\cite{Gross1971}, but differ by about four combined standard deviations from the value of \qty{1.01 \pm 0.03}{\milli\electronvolt} reported by Frova \textit{et al.}~\cite{Frova1975}. The origin of this discrepancy is difficult to assess; it may be related to sample preparation, crystal quality, or residual strain. Irrespective of its origin, our PL spectra are incompatible with a splitting of \qty{1.01}{\milli\electronvolt}: fixing $\dEx$ at this value leaves systematic residuals and degrades the fit. 

All spectra were therefore fitted with $\dEx$ fixed at \qty{0.77}{\milli\electronvolt} and the intensity ratio fixed at $\exp(-\dEx/k_\mathrm{B}T)$, which reduces the number of free parameters and makes the lineshape analysis more robust.

\begin{table}[t]
  \caption{Reported values of the excitonic ground-state splitting $\dEx$ in germanium.}
  \label{tab:splitting}
  \begin{ruledtabular}
  \begin{tabular}{llc}
    Reference & Method & $\dEx$ (meV) \\
    \hline
    This work                      & PL lineshape     & $0.77 \pm 0.05$ \\
    This work                      & Intensity ratio  & $0.7 \pm 0.2$ \\
    Gross \textit{et al.}~\cite{Gross1971}  & Absorption & $0.8 \pm 0.1$ \\
    Frova \textit{et al.}~\cite{Frova1975}  & Absorption & $1.01 \pm 0.03$ \\
  \end{tabular}
  \end{ruledtabular}
\end{table}

\subsection{Lorentzian and Gaussian Broadening}

Processes that randomly interrupt the phase evolution of the exciton, such as collisions, broaden the emission homogeneously. The theoretical lineshapes discussed above are therefore convolved with a Lorentzian function of full width at half maximum $\GL$,

\begin{equation}
  I_{\mathrm{L}}(E) = \int_{-\infty}^{\infty}  \, I_{0}(E')\,
  \frac{\GL/2\pi}{(E'-E)^{2} + (\GL/2)^{2}} dE'.
  \label{eq:lorentz}
\end{equation}

The limited instrumental spectral resolution is incorporated into the analysis by convolving the lineshape with a Gaussian function, 

\begin{equation}
  I_{\mathrm{LG}}(E) = \int_{-\infty}^{\infty} I_{\mathrm{L}}(E')\,
  \frac{1}{\sigma\sqrt{2\pi}}
  \exp\!\left(-\frac{(E'-E)^{2}}{2\sigma^{2}}\right)dE' ,
  \label{eq:finalLineshape}
\end{equation}

\noindent where the standard deviation $\sigma$ characterizes the spectral resolution. It is determined experimentally using spectral calibration lamps, $\sigma= \qty{0.09}{\milli\electronvolt}$. Gaussian broadening can also arise from inhomogeneous effects, such as isotopic disorder. This contribution in $^{\mathrm{nat}}$Ge is at least one order of magnitude smaller~\cite{Cardona1993} than the broadening considered above. 

\subsection{Homogeneous character of the broadening}

\begin{figure}[t]
  \centering
  \includegraphics[width=\linewidth]{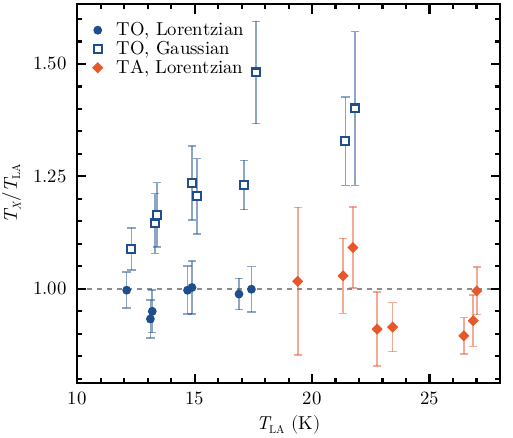}
  \caption{Ratio of the electronic temperatures independently extracted from the TO and LA replicas, as a function of the LA electronic temperature, for Lorentzian (filled circles) and Gaussian (open squares) broadening. Only the Lorentzian model reproduces $T_{\mathrm{TO}} = T_{\mathrm{LA}}$. The TA to LA ratio is shown for the Lorentzian broadening (diamonds).}
  \label{fig:lorentztest}
\end{figure}

To establish that the data require Lorentzian rather than Gaussian broadening (beyond instrumental contribution), we exploit the fact that the electronic temperature is common to all phonon replicas and can be extracted independently from each one. Figure~\ref{fig:lorentztest} compares the electronic temperature ratios independently extracted from the TO and TA replicas, $\nicefrac{T_{\mathrm{TO}}}{T_{\mathrm{LA}}}$ and $\nicefrac{T_{\mathrm{TA}}}{T_{\mathrm{LA}}}$, using the LA replica as a reference, when all phonon-assisted transitions are fitted with a Lorentzian or a Gaussian broadening function. These two lineshapes differ mostly in their wings. Because the TO replica lies only $\sim 8.6$~meV below the much stronger LA replica, it sits on the low-energy wing of the latter, and any error in the shape of that wing propagates into the TO fit and biases $T_{\mathrm{TO}}$. The TA replica, in contrast, is well separated from the LA replica and serves as a control: $\nicefrac{T_{\mathrm{TA}}}{T_{\mathrm{LA}}}$ should be close to 1 irrespective of the broadening function. 

This is what Fig.~\ref{fig:lorentztest} demonstrates. The control ratio $\nicefrac{T_{\mathrm{TA}}}{T_{\mathrm{LA}}}$ is close to 1 with Lorentzian broadening, with a mean over all spectra of $0.97 \pm 0.02$. Gaussian broadening gives similar ratios (not shown), but larger fit residuals. The ratio $\nicefrac{T_{\mathrm{TO}}}{T_{\mathrm{LA}}}$, in contrast, depends strongly on the choice of lineshape. With Lorentzian broadening, it is close to 1 over the whole range of temperature with a mean of $0.98 \pm 0.03$. With Gaussian broadening, it increases from 1.09 to 1.48 as $T_{\mathrm{LA}}$ increases. Again, fit residuals favor the Lorentzian here, but this temperature-consistency test is a more stringent discriminator, because it amplifies lineshape wing effects. It establishes that the broadening is Lorentzian, as expected for homogeneous dephasing, and supports interpreting $\GL$ in terms of the coherence time $\Ttwo$. 

Several effects are not included in the model: band non-parabolicity, warping and anisotropy of the valence band, the wavevector dependence of the phonon-assisted matrix elements and the dispersion of the participating phonons, and departures from a thermal Boltzmann distribution. These omissions mainly affect the high-energy tails of the replicas, where only minor departures from the fit can be observed using a logarithmic scale (see Fig.~\ref{fig:spectra}). Hence, $I_{\text{ LG}}$ captures the essential physics of the experimental data discussed in this work without the added burden of additional parameters.

\subsection{Parameters and replica energies}

As described above, the splitting $\dEx$ and the Gaussian broadening $\sigma$ are held constant. Phonon energies and peak amplitudes are freely adjusted, as are the electronic temperature $T$ and the homogeneous broadening $\GL$ shared by all phonon replicas within a spectrum. With this single set of parameters, the model reproduces the measured spectra over three orders of magnitude in intensity (Fig.~\ref{fig:spectra}), and yields the relative energies and intensities of the four replicas listed in Table~\ref{tab:replicas}. Uncertainties reflect the spread over several spectra. Thomas \textit{et al.}~\cite{Thomas1979} first resolved all four one-phonon replicas, but reported their relative intensities only approximately and did not tabulate the replica energies. Table~\ref{tab:replicas} provides both with uncertainties. These energy separations can be compared with the L-point phonon energies measured by inelastic neutron scattering at 80~K~\cite{Nilsson1971, Nilsson1972}, which give $8.44\pm0.15$, $2.81\pm0.12$ and $19.69\pm0.12$~meV for TO$-$LA,
LO$-$LA and LA$-$TA, respectively. The TO$-$LA and LO$-$LA separations agree within uncertainty. The LA$-$TA separation exceeds the neutron value by 0.4~meV, but the neutron measurement of the TA($L$) phonon is expected to be biased towards higher frequency because of the presence of a saddle point at $L$ \cite{Nilsson1972}.

\begin{table}[t]
\caption{Edge energies and integrated intensities of the TO-, LO-, and TA-assisted replicas relative to the LA-assisted replica, obtained from the fitted onset of each theoretical lineshape before broadening.}
  \label{tab:replicas}
  \begin{ruledtabular}
  \begin{tabular}{lcc}
    Replica & $ E_{\mathrm{LA}} -E $ (meV) & $I/I_{\mathrm{LA}}$ \\
    \hline
    TO & $8.55 \pm 0.05$ & $0.143 \pm 0.005$ \\
    LO & $2.4 \pm 0.3$   & $0.017 \pm 0.005$ \\
    LA & $0$                     & $1$ \\
    TA & $-20.1 \pm 0.1$  & $0.025 \pm 0.002$ \\
  \end{tabular}
  \end{ruledtabular}
\end{table}

\section{Power dependence: identifying the colliding particles}
\label{sec:power}

The power dependence of $\GL$ provides the most direct evidence for identifying the collision mechanism. The relevant scaling follows from the power-exponent framework developed by Schmidt \textit{et al.}~\cite{Schmidt1992} and Spindler \textit{et al.}~\cite{Spindler2019}. Under the linear excitation conditions of our experiments, the integrated PL intensity and hence the exciton density scales as $n_x \propto \Plas$. Since excitons and free carriers are linked by the mass action law, $n_x \propto n_e n_h$, and $n_e = n_h$ in undoped material, the free carrier densities each scale as $n_e, n_h \propto \sqrt{\Plas}$. Combined with Eq.~(\ref{eq:weisskopf}), the measured power exponent of $\GL$ therefore identifies the species responsible for the coherence-limiting collisions: an exponent of $1$ for exciton--exciton collisions, and $1/2$ for collisions with free carriers.

\begin{figure}[t]
  \centering
  \includegraphics[width=\linewidth]{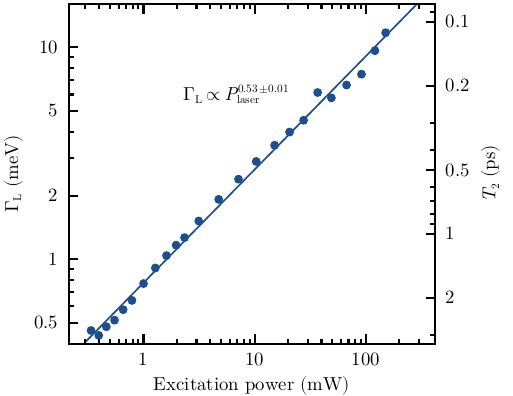}
   \caption{Lorentzian broadening $\GL$ (FWHM) of the LA-assisted transition versus excitation power. The line is a power-law fit with exponent $0.53\pm0.01$. The right axis gives the corresponding coherence time $\Ttwo = 2\hbar/\GL$.}
  \label{fig:power}
\end{figure}

Figure~\ref{fig:power} shows $\GL$ for the LA-assisted transition as a function of laser power on logarithmic scales. The data follow a power law with exponent $0.53\pm 0.01$ over almost three orders of magnitude in excitation power. This square-root scaling directly indicates that decoherence follows the free carrier density rather than the exciton density, $ \GL \propto n_{e}+n_{h} \propto \sqrt{\Plas}$, ruling out exciton--exciton collisions as the dominant mechanism.

This relation implies a connection between two intrinsic observables of the photoluminescence itself, independent of laser power or of any other instrumental parameter: 
\begin{equation}
I_{\mathrm{PL}} \propto n_{e}n_{h} \propto \GL^{2}. \label{eq:quadratic}
\end{equation}

\begin{figure}[t]
  \centering
  \includegraphics[width=\linewidth]{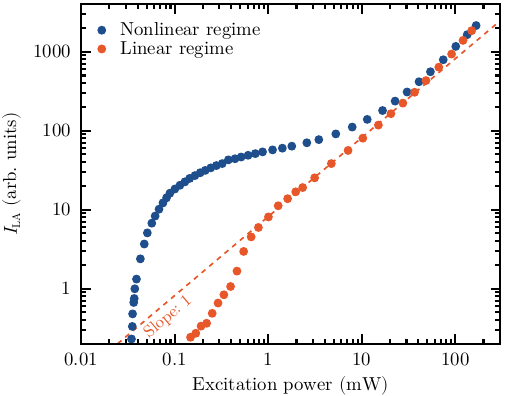}
  \caption{Intensity of the LA-assisted exciton luminescence as a function of the excitation power for two distinct emission regimes, linear and nonlinear. The nonlinear regime is characterized by a sharp threshold in both laser power and temperature, with a PL yield enhanced by more than two orders of magnitude relative to the linear regime. This regime is used to test the generality of Eq.~(\ref{eq:quadratic}).}
  \label{fig:NonLinearPL}
\end{figure}

\noindent Since neither the collision rate nor mass action involves the laser power, this quadratic relation should hold regardless of the mechanism that sets the carrier density. In the linear regime, the exponents of Fig. \ref{fig:power} already imply $I_{\mathrm{PL}} \propto \GL^{1/0.53} \approx \GL^{1.9}$. The most stringent test comes from excitation regimes in which $I_{\mathrm{PL}}$ is strongly nonlinear in $\Plas$. Fig. \ref{fig:NonLinearPL} shows the PL intensity of the LA-assisted transition as a function of laser power. The linear regime is the most commonly encountered (red points), where the relationship $I_{\mathrm{PL}} \propto \Plas$ holds over an extended range, approximately three decades in excitation power, with some deviation from linearity only observed at the lowest excitation values. For some measurements, we  observe a regime in which the PL yield at low excitation is enhanced by more than two orders of magnitude relative to the usual behavior (blue points), with a sharp threshold in both laser power and temperature; a change of $0.2$~K in temperature is sufficient to suppress it entirely. The emission lineshapes are unaffected, no additional spectral features appear, and the effect is uniform across the sample. The origin of this enhanced emission and strongly nonlinear behavior is not yet understood, but it will be used to test the generality of Eq.~(\ref{eq:quadratic}). 

\begin{figure}[t]
  \centering
  \includegraphics[width=\linewidth]{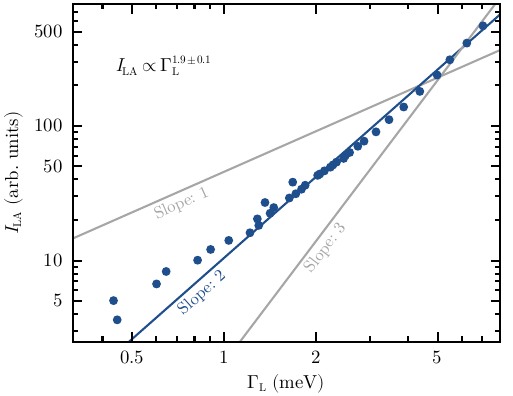}
  \caption{Intensity of the LA-assisted exciton luminescence as a function of the Lorentzian broadening under the highly nonlinear regime illustrated in Fig. \ref{fig:NonLinearPL}. Even in this case, the near-quadratic relation, $I_{\mathrm{PL}} \propto \GL^{1.9\pm0.1}$ demonstrates that $\GL$ tracks the free carrier density.}
  \label{fig:quadratic}
\end{figure}

Figure~\ref{fig:quadratic} verifies this experimentally by plotting the LA-assisted exciton luminescence intensity against the Lorentzian broadening of the nonlinear emission regime presented in Fig. \ref{fig:NonLinearPL}. As can be observed, the data follow a near-quadratic relation and the best fit yields  $I_{\mathrm{PL}} \propto \GL^{1.9\pm0.1}$. It rules out the alternative interpretation of Fig.~\ref{fig:power} that $\GL$ and $I_{\mathrm{PL}}$ merely share a common dependence on laser power. Instead, it shows that $\GL$ follows the free carrier density itself, whatever mechanism establishes that density. Equation~(\ref{eq:quadratic}) is therefore a general relation, independent of excitation regime, and establishes $\GL$ as a direct optical measure of the free carrier density.

\section{Temperature dependence}
\label{sec:temperature}
Temperature-dependent measurements provide an independent test of the collision mechanism identified above through the thermal dissociation of excitons. The relative populations of free carriers and excitons follow the Saha relation,
\begin{equation}
  \frac{n_{e}n_{h}}{n_{x}} = \frac{N_{c}N_{v}}{N_{x}}
  \exp\!\left(-\frac{\Ex}{k_{B}T}\right),
  \label{eq:saha}
\end{equation}

\noindent where $T$ is the electronic temperature, the $N_i$ are the effective densities of states of the corresponding species and $\Ex$ is the exciton binding energy.  If decoherence is mostly caused by free carriers, $\GL$ should be minimal as $T\to0$, where all carriers are bound into excitons, and should rise steeply as excitons dissociate. Assuming $\GL \propto \nfc$ and a total pair density $\nfc + \nx$ constant, Eq.~(\ref{eq:saha}) determines $\GL(T)$ up to a scale factor, with $\Ex$ as the only other parameter. 

\begin{figure}[!tb]
  \centering
  \includegraphics[width=\linewidth]{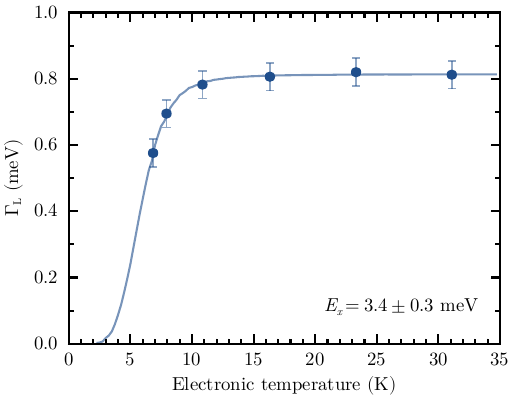}
 \caption{Temperature dependence of the Lorentzian broadening. The solid line is a fit of the exciton dissociation model [Eq.~(\ref{eq:saha})].}
  \label{fig:temperature}
\end{figure}

Figure~\ref{fig:temperature} shows that $\GL$ rises sharply and then remains constant within experimental uncertainty between 15 and \SI{30}{K}, consistent with nearly complete dissociation. The temperature dependences of $\bar v$ and of the carrier lifetime are assumed to compensate approximately over this range\cite{Schenk1992}. The solid line in Fig.~\ref{fig:temperature} is the best fit of the Saha model to the data, yielding an effective binding energy $\Ex = (3.4 \pm 0.3)~\mathrm{meV}$, between the binding energies of the lower and upper excitonic doublets, 4.15 and \qty{3.38}{\milli\electronvolt}, both of which are thermally populated in the fit window.

Collision broadening of excitons in Ge was previously reported by Thomas \textit{et al.}~\cite{Thomas1976}, who attributed it to exciton--exciton collisions. Their measurements were performed between 3.0 and \SI{5}{K}, in the presence of electron--hole droplets, where the exciton density is high and, by their own estimate, the free-carrier density is $10^{-3}$ to $10^{-2}$ of the exciton density. However, their measurements were performed at a fixed excitation power, and could not directly discriminate between exciton-exciton and exciton-carrier collisions. Moreover, the temperature dependence of their linewidth is equally well described by the exciton dissociation model of Eq.~(\ref{eq:saha}), which yields $\Ex=(3\pm1)$~meV using their lattice temperatures, so that their attribution is not unique. Our results do not rule out their interpretation, but since the free-carrier density varies exponentially with temperature, and a free carrier destroys excitonic coherence far more efficiently than an exciton does, identifying the dominant decoherence channel requires measuring both the temperature and the excitation-density dependence of the linewidth.

\section{Exciton coherence in germanium}
\label{sec:coherence}

These results are interpreted in terms of exciton coherence using Eq.~(\ref{eq:T2}). The Lorentzian width gives coherence times $ \Ttwo = \qty{3.8}{\pico\second}$  at the lowest excitation density ($\GL = 0.35$~meV) and \qty{0.11}{\pico\second} at the highest ($\GL \simeq 12$~meV). Because $\hbar/\Tone \ll \GL$ in high-purity Ge, these times are pure-dephasing times: the exciton loses its phase long before it recombines. Germanium PL linewidths are therefore a measure of decoherence. The dephasing is caused by the free carrier gas and Eq.~(\ref{eq:weisskopf}) provides an estimate of the carrier density. With $\rho_{c}$ from Eq.~(\ref{eq:rhoc}), $Q_{4} = 5.75$ and $\bar{v}$ at the fitted electronic temperature, the measured widths correspond to free carrier densities from $\qty{1e15}{\per\centi\meter\cubed}$ at the lowest excitation to \qty{3e16}{\per\centi\meter\cubed} at the highest. 

These order-of-magnitude estimates assume the impact limit for which the collision duration is short compared with $\Ttwo$. At the highest excitation densities, the two become comparable and the estimate is only approximate. In the same range, $\GL$ exceeds the effective binding energy $E_x = 3.4$~meV. This does not necessarily imply exciton dissociation: $\Gamma_L$ reflects the rate of phase-interrupting collisions, most of which shift the optical phase without transferring the energy required for ionization, such that the exciton population remains set by the Saha relation. Consistently, the scaling $\Gamma_L \propto \Plas^{0.53}$ (Fig.~\ref{fig:power}) and the linearity of $I_\mathrm{PL}$ in $\Plas$ (Fig.~\ref{fig:quadratic}) persist without discontinuity across $\GL \approx E_x$.

The power dependence $\GL \propto \Plas^{0.53}$ implies $\Ttwo \propto \Plas^{-0.53}$. No saturation is observed down to $\GL = 0.35$~meV, so the intrinsic coherence time, set by phonons, impurities and disorder in the absence of collisions, exceeds \qty{3.8}{\pico\second}.

Any optically addressed excitation in a germanium device is subject to the same collisional dephasing whenever free carriers are present, whether they are photogenerated, electrically injected or thermally activated. The relation measured here allows the resulting limit on $\Ttwo$ to be estimated from a single PL spectrum. Conversely, it sets the maximum carrier density for a given  excitonic coherence target, and it identifies the free-carrier population, rather than the exciton population, as the quantity to control in the temperature range studied here.

This is particularly relevant for indirect-gap semiconductors such as germanium and silicon, where the exciton coherence time is a key figure of merit for single- or entangled-photon sources and spin--photon interfaces. Because radiative recombination is inefficient in these hosts, and in the defects or nanostructures used to localize excitons, relatively strong above-gap excitation is often needed to reach useful emission rates. Such excitation inevitably creates excess free carriers that shorten $\Ttwo$. Our results therefore suggest that resonant or quasi-resonant excitation will be required to approach the intrinsic coherence limit, a requirement already important in direct-gap materials and even more stringent in indirect-gap semiconductors.

These results on high-purity bulk germanium provide a reference for assessing excitonic decoherence in Ge heterostructures and nanostructures. Epitaxial growth introduces point defects, interfacial roughness, strain fluctuations, and compositional disorder, all of which broaden optical emission. As shown in this work, inhomogeneous contributions can be separated to extract $\GL$. Quantum confinement, in contrast, promotes coherent emission by favoring exciton formation and accelerating radiative recombination towards the Fourier transform limit. Engineered heterostructures and resonant excitation  should provide complementary pathways to control excitonic decoherence in germanium-based devices.

\section{Conclusions}
\label{sec:conclusions}

We have used the Lorentzian width of phonon-assisted photoluminescence as a spectroscopic measure of exciton coherence and identified the colliding particles limiting it. Between 5 and \SI{30}{K}, the coherence is set by collisions with free carriers rather than with other excitons. The power dependence $\GL \propto \Plas^{0.53}$ follows the free-carrier density, and the relation $I_{\mathrm{PL}} \propto \GL^{2}$ holds even in a strongly nonlinear excitation regime, showing that $\GL$ robustly tracks the free-carrier density. The temperature dependence of $\GL$ follows exciton dissociation and yields an effective binding energy of $(3.4\pm0.3)$~meV, between those of the two excitonic doublets. These results complement the exciton--exciton regime identified by Thomas \textit{et al.}\ between 3.0 and \SI{5}{K}, where free carriers are scarce, and complete the picture of excitonic decoherence in germanium. 

No saturation of $\GL$ could be observed at the low excitation, implying that the intrinsic coherence time exceeds \qty{3.8}{\pico\second} and remains to be determined. Reaching it will require minimizing the free-carrier density, through resonant or quasi-resonant excitation. The same strategy applies to excitons bound to defects or confined in nanostructures, whose linewidths include the same collisional contribution whenever free carriers are present.

\begin{acknowledgments}
The work conducted in Montreal was funded with support from the Natural Sciences and Engineering Research Council of Canada (NSERC), the Canada Foundation for Innovation (CFI), and Defence Canada (Innovation for Defence Excellence and Security, IDEaS). PCP and RRS gratefully acknowledge the financial support from the German Federal Ministry for Research, Technology and Space (BMFTR) within the collaborative project LEGEND (grant number 05A23BC2).
\end{acknowledgments}

\section*{Data availability}
The data are available from the authors upon request.

\bibliography{GeDecoherence}

\end{document}